\documentclass[runningheads]{llncs}

\usepackage[T1]{fontenc}
\usepackage{graphicx}
\usepackage{amsmath}
\usepackage{amssymb}
\usepackage{booktabs}
\usepackage{multirow}
\usepackage{tabularx}
\usepackage{xcolor}

\usepackage{hyperref}
\hypersetup{
    colorlinks=true,
    linkcolor=blue,
    citecolor=blue,
    urlcolor=blue
}
\usepackage{float}
\usepackage{orcidlink}
\begin{document}
\title{Adaptive Multimodal Video Retrieval under Resource Constraints for Known-Item Search}
\titlerunning{Adaptive Multimodal Video Retrieval under Resource Constraints}
%
\author{
Son Q. D. Phan$^{*}$\orcidlink{0009-0008-4507-4130}\and
Hoang-Quan Nguyen$^{*}$\orcidlink{0009-0008-5048-8899}\and
Hong Phuc Nguyen Ho$^{*}$\orcidlink{0009-0002-6781-8483}\and
Minh-Nguyen Chu$^{*}$\orcidlink{0009-0000-5125-2994}\and
Tien Dung Nguyen$^{*}$\orcidlink{0009-0008-6491-7770}\and
Van-Thinh Vo$^{\dagger}$\orcidlink{0009-0009-4815-1397}\and
Nhat-Tan Doan$^{\dagger}$\orcidlink{0009-0002-1034-6905}\and
Loi Nguyen Khanh$^{\dagger}$\orcidlink{0000-0003-4300-491X}
}
\authorrunning{S. Q. D. Phan et al.}
%
\institute{
HCMUT EE Machine Learning \& IoT Lab,\\
Ho Chi Minh City University of Technology, VNU-HCM, Vietnam\\
\email{\{son.phanquocdai, quan.nguyenquan15325,
nguyen.hohongphuc, nguyen.chuminhpodd106, dung.nguyensmilingbk, thinh.vovan, tan.doan.bku, nkloi\}@hcmut.edu.vn}
}

\maketitle              
\begingroup
\renewcommand{\thefootnote}{}
\footnotetext{$^{*}$These authors contributed equally to this work.}
\footnotetext{$^{\dagger}$Corresponding authors.}
\endgroup

\begin{abstract}
Interactive known-item search seeks an exact video moment under time and hardware constraints. Visual retrieval alone can miss text, speech, and actions, while additional models increase memory use and latency. We present two retrieval strategies over shared visual, caption, OCR, and ASR indexes. Hardware Adaptive Multimodal Retrieval (HAMR) supports CPU and GPU configurations with optional vision-language reranking. LLM Managed Sparse Dense Retrieval (LMSDR) uses a hosted language model to rewrite queries, select channels, and set fusion weights while retaining one local dense encoder. Offline evaluation on TKIS, QA, and TRAKE queries from the Ho Chi Minh City AI Challenge 2026 shows task-dependent effectiveness--latency trade-offs: CPU Lite achieves synthetic KIS MRR of 0.334 versus 0.328 for GPU, while reranking improves audited KIS and TRAKE at increased latency. Our team, MLIoT\_GPUOverHeat, scored 79.1/86 points in the qualifying round and received an overall assessment of ``Good'' in the final round across 35 TKIS, QA, TRAKE, and VKIS queries.

\end{abstract}
\section{Introduction}

Interactive known-item search (KIS) requires locating an exact video moment from partial memory under time constraints, rather than returning several relevant clips. Applications include lifelog, broadcast, and surveillance archives. The Video Browser Showdown (VBS)~\cite{schoeffmann2012video} and Lifelog Search Challenge (LSC)~\cite{tran2026introduction} evaluate this setting. The Ho Chi Minh City AI Challenge 2026 (AIC 2026)~\cite{AIChallenge2026,hcmaichallenge2026} follows these formats with textual KIS (TKIS), video KIS (VKIS), video question answering (QA), and temporal retrieval and alignment of key events (TRAKE).

Visual embeddings such as Jina~\cite{honicke2026jina} cannot satisfy every query: targets may depend on street signs, dialogue, or captioned actions. Combining caption models, visual encoders, and rerankers improves recall but can exceed workstation GPU memory and introduce disruptive delays. We investigate \textit{how retrieval can balance accuracy and computational constraints as hardware and query requirements vary}.

For the Ho Chi Minh City AI Challenge 2026, Team MLIoT\_GPUOverHeat proposes two complementary retrieval strategies over shared visual, caption, OCR, and ASR indexes. Hardware Adaptive Multimodal Retrieval (HAMR) supports GPU-based visual and dense caption retrieval with optional reranking, or CPU Lite with SQLite FTS5 caption search and no GPU memory use. LLM Managed Sparse Dense Retrieval (LMSDR) pairs visual search with BM25 caption retrieval; a hosted LLM routes queries, activates relevant channels, and assigns weights without an additional local model.

Our contributions are:
\begin{itemize}
    \item Hardware and query adaptation through HAMR and hosted LLM control of rewriting, channel selection, and fusion in LMSDR.
    \item Evaluation of effectiveness--latency trade-offs between GPU pipelines with dense caption retrieval and BM25/SQLite FTS5 alternatives under hardware constraints.
    \item Evaluation on AIC 2026 TKIS, QA, and TRAKE queries, complemented by team-level final-round results across all four tasks.
\end{itemize}

\section{Related Work}

Interactive retrieval uses operator feedback to refine queries after inspecting candidate grids~\cite{sauter2025dres}. Visual models such as Jina~\cite{honicke2026jina} represent scene appearance, while OCR~\cite{pbcquoc_vietocr}, speech transcription~\cite{le2024phowhisper}, and captions~\cite{xing2025caprl} provide complementary evidence about on-screen text, dialogue, and object interactions. Reciprocal Rank Fusion (RRF)~\cite{cormack2009rrf} combines these channels without score calibration. Text retrieval uses dense embeddings for semantic matching or sparse BM25~\cite{bm25_robertson} for efficient keyword matching.

Vo et al.~\cite{vo2025enhanced} combine LLM query expansion with cross-modal temporal event retrieval. VidAlign~\cite{nguyen2025vidalign} integrates temporal alignment and LLM-assisted query formulation. Other approaches generate channel-specific queries~\cite{zhu2026large} or use vision-language models (VLMs) to rescore top frames~\cite{li2026qwen3vl}.

Whereas prior LLM-assisted systems emphasize expansion, formulation, or alignment, we adapt the retrieval pipeline to hardware and query-specific evidence. VLM rescoring incurs multi-second delays and substantial GPU memory use; its effectiveness--latency trade-off under fixed budgets remains insufficiently studied. We compare CPU, GPU, and GPU+VLM HAMR configurations with LMSDR on a common benchmark.

\section{System Overview}

\begin{figure}[htbp]
    \centering
    \includegraphics[width=0.65\linewidth]{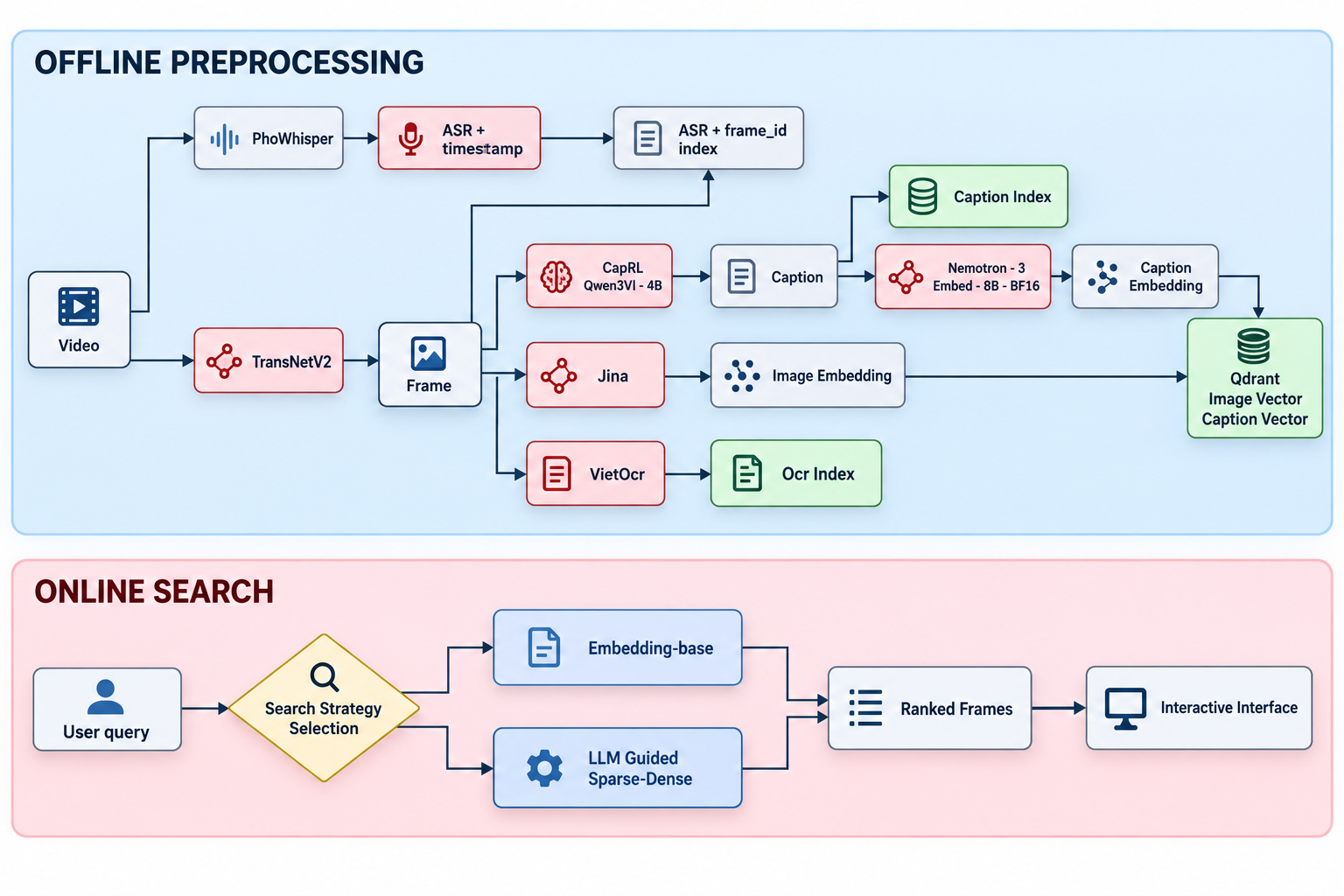}
    \caption{Overall architecture.}
    \label{fig:system_overview}
\end{figure}

The interactive KIS pipeline also retrieves QA evidence and TRAKE events (Sec.~\ref{subsec: retrieval-configurations}). Offline (Fig.~\ref{fig:system_overview}), TransNetV2~\cite{soucek2020transnet} segments videos into shots for representative keyframe extraction. Jina~\cite{honicke2026jina}, CapRL~\cite{xing2025caprl}, and VietOCR~\cite{pbcquoc_vietocr} generate keyframe embeddings, captions, and scene text. PhoWhisper~\cite{le2024phowhisper} produces timestamped transcripts, whose segments are aligned to the nearest keyframes. Each evidence source has a separate index.

Online, HAMR supports CPU-only execution or a 12~GB GPU with dense caption retrieval and optional VLM reranking. LMSDR targets 8~GB GPUs, using Jina as its only local dense encoder and BM25 over the same captions. Both return ranked frames in a common format to the shared interface (Sec.~\ref{sec:interactive_system}).


\section{Retrieval Strategies}
\label{sec:retrieval_strategies}

\begin{figure}[htbp]
    \centering
    \begin{minipage}[c]{0.60\textwidth}
        \centering
        \includegraphics[width=\linewidth]{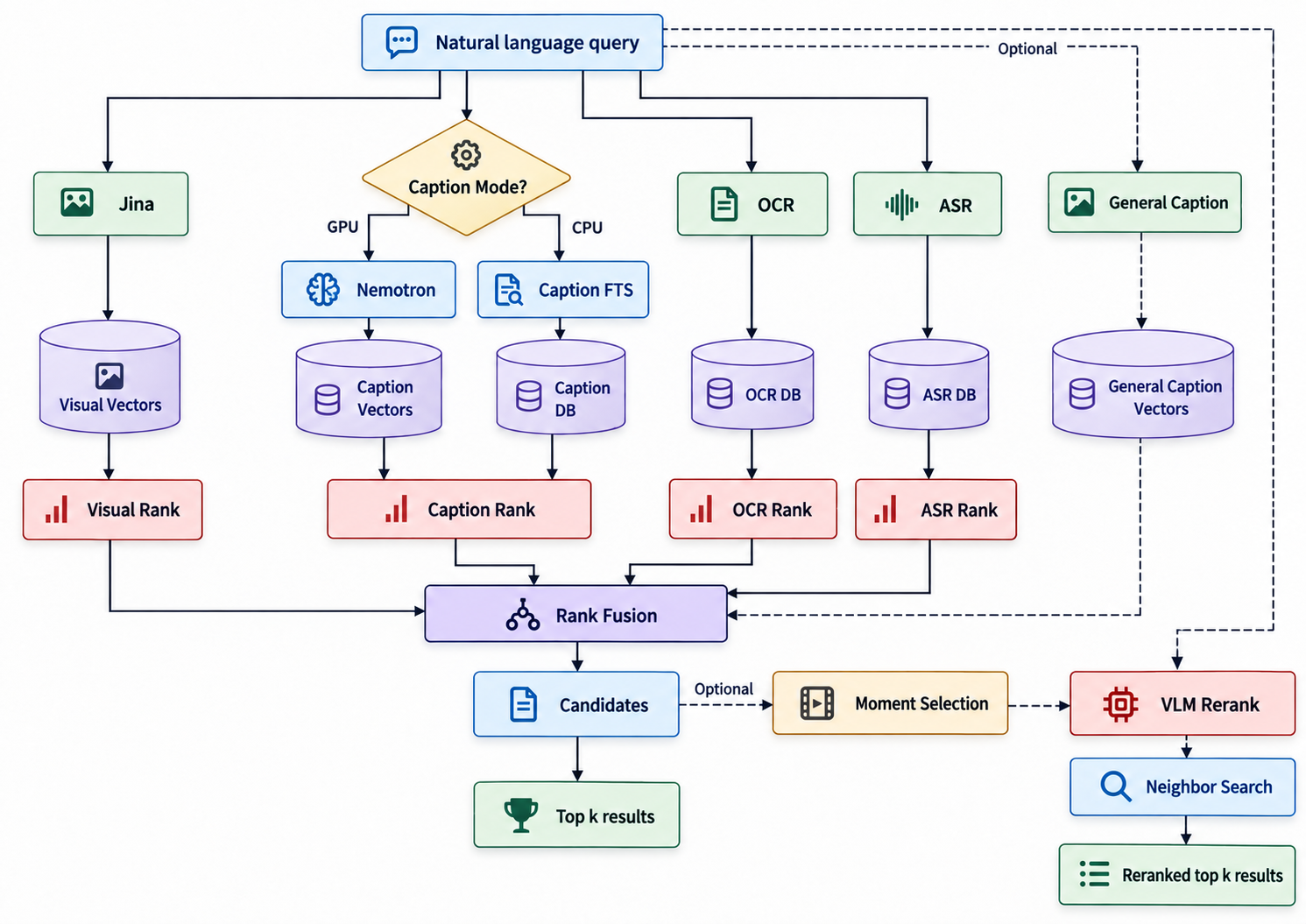}

        \vspace{1mm}
        \small (a) HAMR
    \end{minipage}
    \hfill
    \begin{minipage}[c]{0.36\textwidth}
        \centering
        \includegraphics[width=\linewidth]{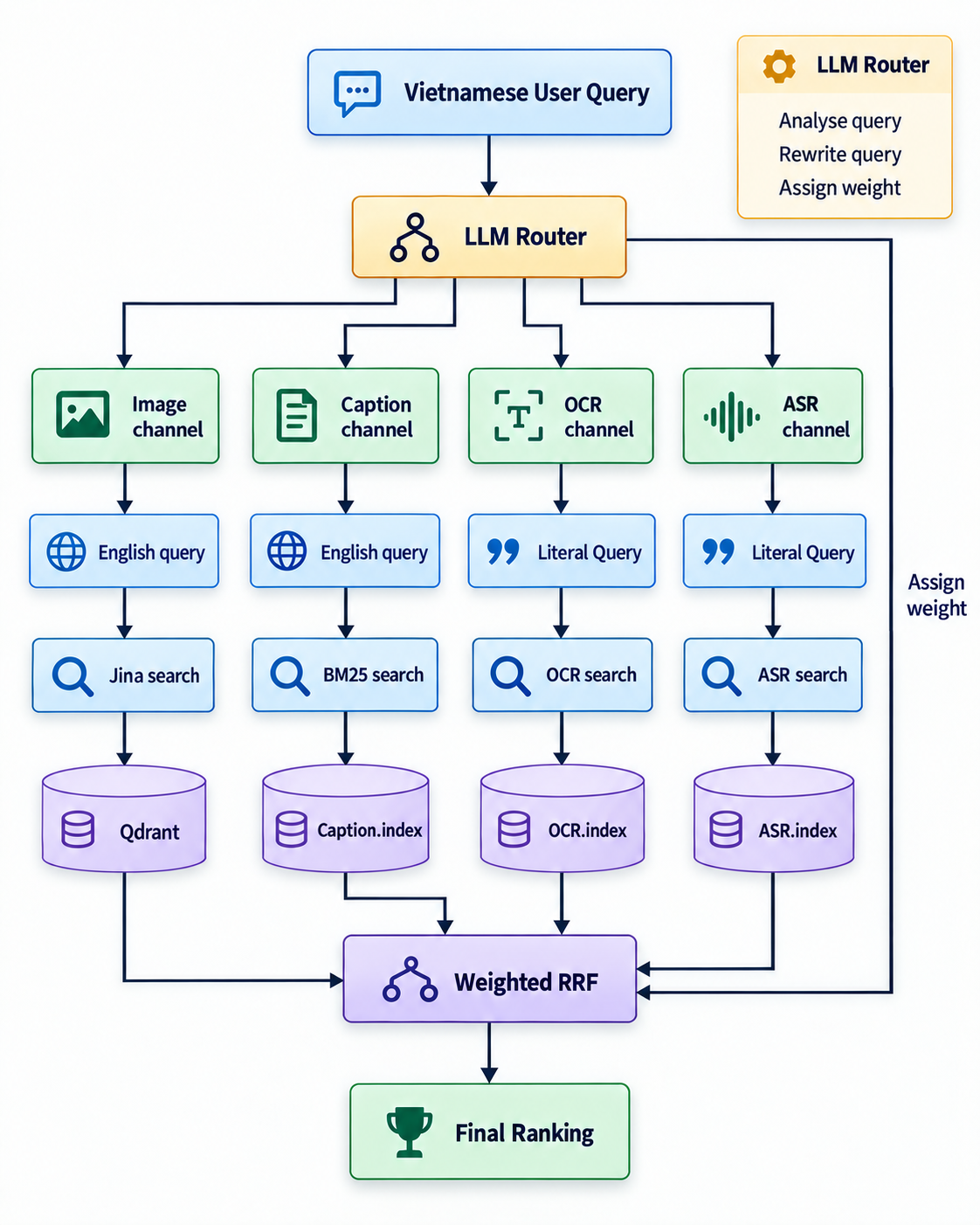}

        \vspace{1mm}
        \small (b) LMSDR
    \end{minipage}

    \caption{The two retrieval strategies.}
    \label{fig:retrieval_strategies}
\end{figure}

Both strategies use visual, caption, OCR, and ASR evidence (Fig.~\ref{fig:retrieval_strategies}). HAMR uses a hardware-appropriate configuration selected by the user; LMSDR adapts channels to each query through LLM control.

\subsection{Hardware Adaptive Multimodal Retrieval (HAMR)}
\label{sec:user_configured}

HAMR retains four channels and a shared interface across CPU/GPU configurations. Weighted RRF~\cite{cormack2009rrf} avoids calibrating cosine and lexical scores. Visual, caption, and OCR channels each return up to 600 frames. ASR segments span multiple keyframes, so ASR reweights existing candidates rather than adding them. For frame $f$ in video $v(f)$,
\begin{equation}
S(f)=\sum_{m\in\{\mathrm{vis},\mathrm{cap},\mathrm{ocr}\}}\frac{w_m}{k+r_m(f)}
+\frac{\omega_{\mathrm{ocr}}}{k+\rho_{\mathrm{ocr}}(v(f))}
+\phi_{\mathrm{asr}}(f),
\label{eq:user_rrf}
\end{equation}
where $r_m(f)$ is the channel rank (zero contribution if absent), $k=60$, and $\rho_{\mathrm{ocr}}(v)$ is the video's best OCR rank, applied only if $f$ has no OCR match. The ASR term $\phi_{\mathrm{asr}}(f)$ uses $w_{\mathrm{asr}}$ and the rank of the retrieved segment containing $f$, or $\omega_{\mathrm{asr}}$ and the video's best segment rank for video-only matches; otherwise it is zero. Fixed weights $(w_{\mathrm{vis}},w_{\mathrm{cap}},w_{\mathrm{ocr}},w_{\mathrm{asr}})=(0.50,0.42,0.16,0.12)$, $\omega_{\mathrm{ocr}}=0.04$, and $\omega_{\mathrm{asr}}=0.035$ were tuned on development queries outside the evaluation sets.

The optional Qwen3-VL-Reranker-2B~\cite{li2026qwen3vl} scores query--frame pairs jointly to distinguish nearly identical frames. Of 600 candidates, the best 100 moments are retained after suppressing keyframes within three positions of a better candidate. The VLM scores one frame per moment at $448\times256$ pixels, rescores the best 20 at $736\times416$, and scores three keyframes on each side of the best 10 moments. Its scores reorder candidates without addition to RRF. Drawing the final list from all 600 frames allows R@100 to change.

GPU retrieval combines Jina and NF4-quantized Nemotron~\cite{nvidia2026nemotron} caption embeddings, using about 8.3\,GiB; the INT4 reranker raises peak usage to 11.7\,GiB. CPU Lite uses BM25~\cite{bm25_robertson} over SQLite FTS5~\cite{sqlite_fts5} captions. OPUS-MT~\cite{tiedemann2020opusmt} translates Vietnamese queries for English captions; RRF fuses original and translated queries. Jina executes on the CPU with reranking disabled, retaining all four sources without GPU memory use.

\subsection{LLM Managed Sparse Dense Retrieval (LMSDR)}
\label{sec:llm_managed}

LMSDR targets 8~GB GPUs with four available channels and Jina as the only local dense model. A hosted LLM rewrites each Vietnamese query for individual channels, selects channels, and assigns weights. It generates visual descriptions for Jina, shorter English queries matching caption vocabulary for BM25, and literal names, numbers, places, and quoted phrases for OCR/ASR. Jina searches Qdrant image vectors; caption BM25 replaces a second embedding model, while OCR/ASR use separate text indexes. Weighted RRF combines the selected ranked lists:
\begin{equation}
S(f\mid q)=\sum_{m\in\mathcal{M}(q)}\frac{w_m(q)}{k+r_m(f)},
\label{eq:llm_rrf}
\end{equation}
where $\mathcal{M}(q)$ contains selected channels, $r_m(f)$ is the frame's channel rank, $w_m(q)$ is the LLM-assigned weight, and $k=60$.

\section{Interactive System}
\label{sec:interactive_system}

\begin{figure}[htbp]
    \centering
        \includegraphics[width=0.65\linewidth]{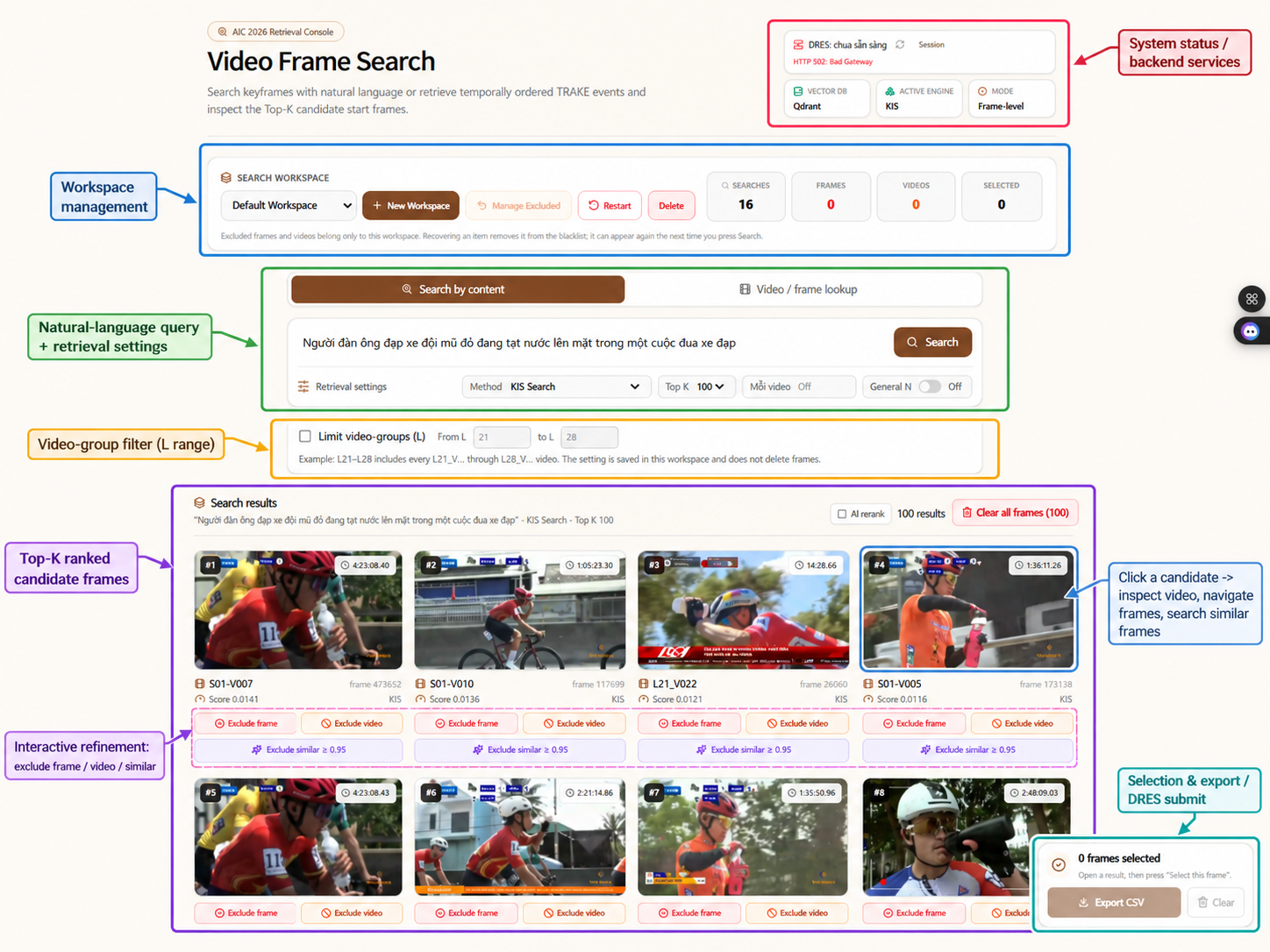}
    \caption{Interactive interface. The operator enters a query, inspects the ranked frames, excludes irrelevant results, and submits verified frames.}
    \label{fig:interactive_ui}
\end{figure}

The interface (Fig.~\ref{fig:interactive_ui}) integrates search, inspection, refinement, and submission. Operators enter natural-language queries and select the method and result count. Initial rankings appear immediately; optional background VLM reranking updates them upon completion, retaining the original ranking on failure.

Selecting a frame opens its video position for frame-by-frame inspection. Similar-frame search fuses Jina and caption rankings with RRF weights 0.6 and 0.4, supporting exploration of nearby moments without reformulation.

Workspace exclusions remove individual frames, entire videos, or frames with Jina cosine similarity $\geq0.95$ to a selected frame. Exclusions accompany subsequent searches without modifying indexes or models.

Verified frames can be saved, exported as CSV, or submitted to DRES~\cite{sauter2025dres} with a second confirmation. Unreliable timestamps block KIS and QA submissions.

\section{Experimental Setup}
\label{sec:experimental_setup}
\subsection{Dataset and Evaluation Protocol}
The AIC 2026 collection contains approximately 524 video hours; our index covers 1,487 videos and 921,782 keyframes. Offline evaluation uses: \emph{Synthetic KIS}, comprising 180 LLM-generated queries over four videos (100 visual, 40 OCR, 40 ASR), each targeting one keyframe; \emph{Audited KIS}, comprising 55 preliminary-round queries with submitted frames as targets; and \emph{QA/TRAKE}, comprising 16 QA and 3 TRAKE queries from those submissions plus 36 TRAKE queries with team-annotated intervals for three or four events. Synthetic ASR targets are keyframes nearest transcript midpoints. Individual preliminary verdicts are unavailable, although the round score indicates few incorrect submissions. Every configuration searches the full collection, returning 100 candidates without per-video limits. Requests execute sequentially; latency excludes the first request.

\subsection{Retrieval Configurations}
\label{subsec: retrieval-configurations}
HAMR's CPU Lite, GPU, and GPU+VLM configurations (Sec.~\ref{sec:user_configured}) run on a Ryzen~5~7500F workstation with 32~GB RAM and a 12~GB RTX~5070. Offline QA submits questions to the KIS pipeline without evaluating answer generation. TRAKE retrieves each event's top 100 candidates; within videos retrieved for every event, beam search (width 100) retains strictly chronological sequences maximizing $\sum_i 1/(60+r_i)$. LMSDR (Sec.~\ref{sec:llm_managed}) runs on an 8~GB RTX~4060. Among synthetic queries, 140 use Groq-hosted \texttt{gpt-oss-20b}~\cite{openai2025gptoss}, 20 Claude Sonnet~5.5, and 20 an OpenAI Codex model. Hardware, caption indexes, and LLM backends differ; this compares complete systems rather than isolating LLM effects.

\subsection{Metrics}
For offline evaluation, $r_q$ denotes the first correct candidate's rank ($1/r_q=0$ if absent). We report mean reciprocal rank (MRR)~\cite{voorhees1999mrr} and recall:
\[
\mathrm{MRR}=\frac{1}{|Q|}\sum_{q\in Q}\frac{1}{r_q},\qquad
\mathrm{R@}K=\frac{1}{|Q|}\sum_{q\in Q}\mathbf{1}[r_q\leq K].
\]
Synthetic evaluation requires the exact target keyframe. For audited KIS, QA, and TRAKE, target positions are uncertain and neighboring shot keyframes are nearly identical; correctness requires the target video and a position within 100 source frames (4~s at 25~fps). TRAKE additionally requires the correct event count and chronological order, with each frame within 100 frames of its annotated interval. Latency measures total request time after the first request. Paired randomization tests compare per-query reciprocal ranks using 20,000 sign flips.

Final-round scores (Sec.~\ref{subsec:final_round_results}) are reported unchanged: organizer feedback provides neither a scoring formula nor maximum task scores.

\section{Experimental Results}
\label{sec:experimental_results}

\subsection{Synthetic KIS Results}

Overall MRR is similar across configurations (0.318--0.334; Table~\ref{tab:synthetic_kis_results}); GPU comparisons with CPU Lite ($p=0.74$) and GPU+VLM ($p=0.79$) are not significant. Reranking improves visual MRR from 0.368 to 0.436 but reduces OCR MRR from 0.528 to 0.276 ($p=0.004$), moving 21/32 top-10 OCR targets below rank 10. Limited text readability at $448\times256$ likely causes visual rescoring to override lexical evidence. ASR is hardest: GPU finds the correct video in the top 100 for 34/40 queries, but the exact frame for only 9. Transcript spans and ASR's candidate-reweighting role limit localization. CPU Lite is 2.3$\times$ slower than GPU due to CPU-based Jina and translation. LMSDR achieves MRR 0.333 and the highest visual R@10 (65.0\%), but lower OCR R@100 (70.0\% versus 90.0--95.0\%).

\begin{table}[tb]
\centering
\caption{Results on the 180 synthetic KIS queries with exact frame matching. CPU Lite, GPU, and GPU+VLM are configurations of HAMR. Recall is in percent and median latency in seconds.}
\label{tab:synthetic_kis_results}
\setlength{\tabcolsep}{5pt}
\begin{tabular}{llrrrr}
\toprule
Configuration & Query type & MRR & R@10 & R@100 & Latency \\
\midrule
\multirow{4}{*}{CPU Lite}
& Visual (100) & 0.405 & 62.0 & 82.0 & \\
& OCR (40)     & 0.471 & 75.0 & 95.0 & \\
& ASR (40)     & 0.021 & 7.5  & 20.0 & \\
& \emph{All (180)} & 0.334 & 52.8 & 71.1 & 4.4 \\
\midrule
\multirow{4}{*}{GPU}
& Visual (100) & 0.368 & 58.0 & 83.0 & \\
& OCR (40)     & 0.528 & 80.0 & 90.0 & \\
& ASR (40)     & 0.025 & 10.0 & 22.5 & \\
& \emph{All (180)} & 0.328 & 52.2 & 71.1 & 1.9 \\
\midrule
\multirow{4}{*}{GPU+VLM}
& Visual (100) & 0.436 & 49.0 & 85.0 & \\
& OCR (40)     & 0.276 & 30.0 & 92.5 & \\
& ASR (40)     & 0.065 & 7.5  & 20.0 & \\
& \emph{All (180)} & 0.318 & 35.6 & 72.2 & 17.4 \\
\midrule
\multirow{4}{*}{LMSDR$^{*}$}
& Visual (100) & 0.419 & 65.0 & 86.0 & \\
& OCR (40)     & 0.440 & 65.0 & 70.0 & \\
& ASR (40)     & 0.012 & 5.0  & 15.0 & \\
& \emph{All (180)} & 0.333 & 51.7 & 66.1 & 18.2 \\
\bottomrule
\end{tabular}
\\[2pt]
\begin{minipage}{\textwidth}\footnotesize
$^{*}$LMSDR ran on an RTX~4060 with several LLM backends, so its latency includes API calls and its values depend on the backend mix. Other rows ran on one RTX~5070 workstation.
\end{minipage}
\end{table}

\subsection{Audited KIS Results}

Despite temporal tolerance, audited scores remain below synthetic exact-match scores (Table~\ref{tab:audited_kis_results}), suggesting easier generated queries. VLM reranking yields HAMR's only significant improvement: MRR rises from 0.180 to 0.296 ($p=0.04$) and R@1 from 9.1\% to 23.6\%, with unchanged R@10. It mainly promotes near-top targets to rank 1, increasing median latency from 1.7 to 19.9~s. GPU and CPU Lite do not differ significantly ($p=0.45$). LMSDR has the highest R@10/R@100 (41.8\%/61.8\%) but lowest R@1 (3.6\%); its MRR (0.159) is close to CPU Lite's (0.157) and below GPU's (0.180).

\begin{table}[tb]
\centering
\caption{Results on the 55 audited KIS queries with a tolerance of $\pm100$ frames. Recall is in percent and median latency in seconds.}
\label{tab:audited_kis_results}
\setlength{\tabcolsep}{6pt}
\begin{tabular}{lrrrrr}
\toprule
Configuration & MRR & R@1 & R@10 & R@100 & Latency \\
\midrule
CPU Lite & 0.157 & 10.9 & 30.9 & 50.9 & 4.8 \\
GPU      & 0.180 & 9.1  & 38.2 & 56.4 & 1.7 \\
GPU+VLM  & 0.296 & 23.6 & 38.2 & 58.2 & 19.9 \\
LMSDR$^{*}$ & 0.159 & 3.6 & 41.8 & 61.8 & 14.9 \\
\bottomrule
\end{tabular}
\\[2pt]
\begin{minipage}{\textwidth}\footnotesize
$^{*}$Hardware and backends as in Table~\ref{tab:synthetic_kis_results}.
\end{minipage}
\end{table}

\subsection{QA and TRAKE Results}

For QA (Table~\ref{tab:qa_trake_results}), GPU's evidence MRR (0.045) is below CPU Lite's (0.210, $p=0.02$) and GPU+VLM's (0.188, $p=0.03$); estimates remain uncertain with 16 queries. LMSDR leads R@100 (75.0\%) and ties CPU Lite's R@10 (37.5\%), but has lower MRR (0.149) than CPU Lite and GPU+VLM. For TRAKE, reranking achieves MRR 0.338 versus GPU's 0.217 ($p=0.03$) and CPU Lite's 0.146 ($p=0.005$). Reranking each event increases median latency from 5.9 to 80.3~s. LMSDR has the lowest TRAKE MRR (0.051), taking 70.0~s. It finds the correct video in the top 100 for 36/39 queries (92.3\%) and at rank 1 for 20 (51.3\%), but only 2 (5.1\%) meet all event tolerances. Its difficulty is localizing events within the video rather than retrieving the video.

\begin{table}[tb]
\centering
\caption{Evidence retrieval on 16 QA queries and retrieval of ordered events on 39 TRAKE queries, with a tolerance of $\pm100$ frames. Recall is in percent and median latency in seconds.}
\label{tab:qa_trake_results}
\setlength{\tabcolsep}{6pt}
\begin{tabular}{llrrrr}
\toprule
Task & Configuration & MRR & R@10 & R@100 & Latency \\
\midrule
\multirow{4}{*}{QA}
& CPU Lite & 0.210 & 37.5 & 56.3 & 5.3 \\
& GPU      & 0.045 & 12.5 & 50.0 & 2.5 \\
& GPU+VLM  & 0.188 & 31.3 & 50.0 & 26.5 \\
& LMSDR$^{*}$ & 0.149 & 37.5 & 75.0 & 17.1 \\
\midrule
\multirow{4}{*}{TRAKE}
& CPU Lite & 0.146 & 17.9 & 23.1 & 9.8 \\
& GPU      & 0.217 & 25.6 & 30.8 & 5.9 \\
& GPU+VLM  & 0.338 & 41.0 & 41.0 & 80.3 \\
& LMSDR$^{*}$ & 0.051 & 5.1 & 5.1 & 70.0 \\
\bottomrule
\end{tabular}
\\[2pt]
\begin{minipage}{\textwidth}\footnotesize
$^{*}$Hardware and backends as in Table~\ref{tab:synthetic_kis_results}.
\end{minipage}
\end{table}

\subsection{Final-Round Competition Results}
\label{subsec:final_round_results}

The offline comparisons characterize retrieval effectiveness and latency; Table~\ref{tab:final_round_results} adds the organizers' evaluation of our team's final-round performance on 35 queries. The overall assessment was ``Good''.

\begin{table}[htbp]
\centering
\caption{AIC 2026 final-round scores and assessments reported by the organizers. QA denotes Q\&A in the feedback.}
\label{tab:final_round_results}
\setlength{\tabcolsep}{6pt}
\begin{tabular}{lrrl}
\toprule
Task & Queries & Reported score & Organizer assessment \\
\midrule
TKIS  & 15 & 1050.6 & Very Good \\
QA    & 12 &  799.2 & Very Good \\
TRAKE &  3 &   25.0 & Promising \\
VKIS  &  5 &  459.7 & Excellent \\
\bottomrule
\end{tabular}
\end{table}

Together with the offline localization results, the TRAKE assessment motivates further work on multi-event retrieval. These team-level scores do not isolate configurations or failure causes.

\section{Discussion and Conclusion}
\label{sec:discussion}
No configuration dominates: component selection depends on hardware, query evidence, and acceptable latency.

\paragraph{Hardware and query adaptation.}
CPU Lite retains four evidence sources without GPU execution, achieving synthetic MRR 0.334 versus GPU's 0.328 at higher latency (4.4 versus 1.9~s). Neither KIS set shows a significant CPU--GPU difference; this does not establish equivalence. LMSDR achieves synthetic MRR 0.333 on an 8~GB GPU, but lower OCR recall and TRAKE MRR. Hardware, caption-index, and backend differences preclude isolating LLM effects.

\paragraph{Temporal localization and reranking.}
VLM reranking improves audited KIS and TRAKE MRR at substantial latency cost, but degrades synthetic OCR. Selective reranking preserving lexical evidence warrants evaluation. ASR and TRAKE expose localization limitations: LMSDR retrieves 36/39 TRAKE target videos within the top 100, but only two queries meet the event criterion. Temporal alignment remains a priority.

\paragraph{Limitations.}
Synthetic queries cover four videos and use transcript midpoints for ASR targets. Offline competition targets are submitted frames without individual verdicts; most TRAKE intervals are team-annotated, and offline QA measures evidence retrieval rather than answer correctness. Relevance criteria differ across sets. Mixed backends limit attribution; tested deployments do not establish general scalability. Final-round scores describe team performance without isolating retrieval, interaction, or submission decisions; operator search time remains unmeasured.

\paragraph{Conclusion.}
\label{sec:conclusion}
Developed by Team MLIoT\_GPUOverHeat for the Ho Chi Minh City AI Challenge 2026, HAMR and LMSDR offer complementary hardware and query adaptation under resource constraints. Offline experiments show task-dependent trade-offs in effectiveness and latency. Final-round feedback reports ``Good'' overall across four tasks. Future work will control hardware and backends to isolate retrieval/LLM components, broaden query coverage, improve localization, and measure memory use and operator search time.

\begin{credits}
\subsubsection*{Acknowledgement}

We sincerely thank Ho Chi Minh City University of Technology, VNU-HCM, 
for supporting this research. We also extend our gratitude to HCMUT EE
Machine Learning \& IoT Lab for their support of the team's experimental
work.

\end{credits}

%
%
%
%

\end{document}